\documentclass[11pt,a4paper]{article}
\usepackage{jheppub}
\makeatletter\gdef\@fpheader{}\makeatother
\usepackage{amsmath,amssymb,bm,booktabs}
\newcommand{\E}{\mathbb E}
\newcommand{\tr}{\mathrm{tr}}
\newcommand{\dd}{\mathrm d}
\newcommand{\cD}{\mathcal D}
\newcommand{\cH}{\mathcal H}
\newcommand{\TT}{\mathrm{TT}}
\numberwithin{equation}{section}
\allowdisplaybreaks[2]

\title{Spacetime reconstruction from correlations: Curvature inversion and the coarse-grained arrow of time}
\author{Yuanzhang Cui}
\affiliation{School of Mathematics and Statistics, Hubei Normal University, Huangshi, 435002, China}
\emailAdd{cuiyz@hbnu.edu.cn}
\abstract{We study when classical field correlations determine spacetime geometry and when the ensuing geometry reveals the statistics of its source. A controlled Gaussian readout recovers local spatial geometry. For dynamical data, the correlation kernel determines a propagation cone under a rank condition, and two probes with different known masses fix its absolute scale. In a self-consistent, spatially flat and isotropic universe sourced by a single wavenumber shell, curvature evolution distinguishes states with the same initial entropy and stress but opposite field-momentum correlations. With independent records, growth of the maximum entropy at fixed covariance is encoded in a geometric monotone. A reversible two-shell example gives apparent entropy production when its geometry is fitted with a single shell. If the physical spectrum is independently confined to a finite band, a bound limits the contribution that unresolved reversible modes can make to the geometric signal.}

\begin{document}
\maketitle
\raggedbottom

\section{Introduction}\label{sec:intro}

In general relativity, the metric governs the propagation of matter, while the stress tensor determines how the geometry evolves. This interplay gives two ways of using observations. Correlations measured between events can probe the metric, and the subsequent evolution of that metric can reveal differences between matter states with the same instantaneous stress tensor. We investigate which aspects of geometry and matter can be recovered in these two inverse problems.

Black-hole entropy and Hawking radiation establish quantitative links between entropy and geometry \cite{bek,hawk}. Local horizon thermodynamics and vacuum entanglement equilibrium relate these links to the Einstein equation \cite{r39,r60}. In the anti-de Sitter/conformal field theory (AdS/CFT) correspondence, the entropy of a boundary subregion is related to a minimal area in the static bulk \cite{r41}. This relation connects entanglement to bulk connectivity \cite{r40}. The first law of entanglement constrains the linearised bulk dynamics \cite{r37}, while relative entropy links the distinguishability of states in the boundary region to that in the corresponding bulk region \cite{r38}.

We consider an inverse problem in which the input consists of statistical readings with no position labels. Mutual information has been used to reconstruct distances between quantum subsystems \cite{r0}, and work on the asymptotic spectrum of tensors has realised finite Euclidean distances through the logarithms of the values of a Strassen spectral point on binary connection tensors \cite{oa}. In our setting, the measurement protocol specifies which correlations are available. An unmodified mutual information compresses several Gaussian correlations into one number, which raises the question of whether a controlled change in the readout can isolate the combination that determines length.

Propagation data provide a way to extend spatial reconstruction to spacetime. The short-distance behaviour of scalar propagators contains information about the local metric and curvature \cite{r1}, which can be probed by local quantum detectors \cite{r15}. Ultraviolet-regulated correlations have also been used to reconstruct the Einstein tensor \cite{r36}. For smooth classical fields, the correlations with different reference events satisfy a common differential equation. Its principal part fixes the characteristic cone, while the lower-order terms can carry the scale required to recover proper distances. Crucially, while propagation structure identifies the timelike dimension and metric scale from event correlations, it remains symmetric under time reversal and does not by itself distinguish past from future.

The same propagation equation can hold on many backgrounds. In canonical gravity, consistency of successive hypersurface deformations constrains the gravitational generators \cite{hkt,r11}. Gravitational closure relates the generators to the matter equations \cite{r9}. Entropic dynamics uses path independence to couple distributions to geometry \cite{r10,r23}. We use a restricted closure condition to obtain the backreaction of classical second moments.

Once the gravitational dynamics has been specified, the inverse problem can also be posed in the other direction. Rainich-type conditions use curvature to characterise admissible matter sources, including electromagnetic fields, scalar fields and fluids \cite{rain,mw,r43}. In semiclassical cosmology, moments of the two-point function provide a hierarchy of variables coupled to the geometry \cite{r42,r47}. We use a classical model to examine how many of these statistical degrees of freedom can be recovered from finitely many time derivatives of curvature.

Studies of decoherence distinguish the entropy of coarse-grained data from that of the full evolution \cite{r45,r21}. Energy-conserving velocity flips and repeated interactions allow one to track information exchange \cite{r29,r49,r44}. The associated entropy balance can be expressed through system-environment correlations \cite{r30,r48}, and statistical boundary conditions matter even when the full evolution is reversible \cite{r46}. Geometric observations face an additional ambiguity when unresolved modes imitate the signal attributed to entropy production.

We first show that a Gaussian readout with fixed noise strength determines the local spatial metric and that the leading quartic bias cancels in a sectional curvature estimator. For event data, we derive a rank condition for recovering the propagation cone and show how a known mass-squared difference between two probes fixes its scale. We then consider a spatially flat Friedmann--Lema\^{\i}tre--Robertson--Walker (FLRW) spacetime and reconstruct the covariance of a single-shell matter source from its curvature history. By applying both inversions on the same evolving background, we track the sensitivity of the recovered covariance to errors in the inferred metric. Finally, we derive an entropy law for independent records and use a reversible two-shell counterexample to motivate a quantitative test for sources whose spectrum is only known to lie in a finite band.

Sections~\ref{sec:space} and \ref{sec:propagation} develop the spatial and spacetime reconstructions. Sections~\ref{sec:gravity} and \ref{sec:inverse} introduce backreaction and invert the resulting geometry. Section~\ref{sec:records} treats entropy production. Section~\ref{sec:spectrum} studies unresolved spectra, and section~\ref{sec:discussion} discusses the results. The appendices provide independent calculations and tests.

We use signature $(-,+,+,+)$ and natural logarithms. For the backreaction examples, $8\pi G=1$ and $\Lambda=0$. Length and time are measured in units set by the reference comoving wavenumber.

\section{Local spatial geometry from Gaussian mutual information}\label{sec:space}

Recovering spatial structure from unlabelled readings requires a distance insensitive to the readout basis. Mutual information has been used as input for this problem \cite{r0}. We derive a construction with one fixed noise strength.

\subsection{Readout noise and the projection chordal distance}

Let $X_i$ be a centred $k$-component Gaussian vector at label $i$, whitened so that its local covariance is the identity. Its components form an orthonormal frame in the Hilbert space of square-integrable random variables, and $P_i$ denotes the orthogonal projector onto their span. This subspace is a point in a Grassmannian. The projection chordal distance compares the projectors in the Hilbert--Schmidt norm, so it depends only on the subspaces and is unchanged by rotating either readout frame. The principal angles $\theta_\alpha$ describe alignment in successive pairs of directions. Zero angle indicates a shared direction, and a right angle indicates orthogonality. Their cosines are the singular values of the whitened cross-covariance. With $s_\alpha=\sin^2\theta_\alpha$, the Gaussian mutual information and the chordal distance take the forms \cite{r2,boets}
\begin{equation}
 e^{-2I(X_i;X_j)}=\prod_{\alpha=1}^k s_\alpha,\qquad
 d_0^2(i,j)=\frac{\tr[(P_i-P_j)^2]}{2k}=\frac1k\sum_{\alpha=1}^k s_\alpha .
\end{equation}
For $k=1$, $d_0=e^{-I}$. For $k>1$, the product does not generally determine the sum. In fact, $e^{-I/k}$ need not satisfy the triangle inequality. Consider two independent channels with local metrics $\mathrm{diag}(1,16)$ and $\mathrm{diag}(16,1)$. The leading coefficient of $e^{-I/2}$ is $2$ along either axis and $\sqrt{17}$ along their sum, in units of the coordinate increment. Since $\sqrt{17}>4$, sufficiently small triples violate the inequality.

To recover the sum of the $s_\alpha$ from a mutual-information measurement, we perturb one readout with independent standard Gaussian noise $Z$ of known strength. This change is made at the measurement stage, with the original Gaussian ensemble held fixed. The resulting observable is
\begin{equation}
 I_\zeta(i,j)=I\!\left(X_i;\sqrt \zeta\, X_j+\sqrt{1-\zeta}\,Z\right),\qquad 0<\zeta<1 .
\end{equation}
Comparing a reading with its own noisy copy gives the reference value $I_{\zeta}^*=-k\ln(1-\zeta)/2$. The deficit relative to this reference measures the change in mutual information when the noisy readout is taken at a different label. Setting $b=\zeta/(1-\zeta)$---the signal-to-noise ratio of the noisy Gaussian readout channel \cite{gsv}---turns the deficit into a sum of logarithms. The inequality $0\le u-\ln(1+u)\le u^2/2$ then controls its difference from the chordal distance:
\begin{align}
 D_\zeta^2(i,j)&=\frac{2\big(I_\zeta^*-I_\zeta(i,j)\big)}{kb}
 =\frac1{kb}\sum_{\alpha=1}^k\ln(1+b s_\alpha),\\
 0&\le d_0^2-D_\zeta^2\le \frac{bk}{2}d_0^4 .
\end{align}
For fixed $0<\zeta<1$, the difference of the squared distances is quartic in the separation and scales linearly with the channel signal-to-noise ratio $b$, reflecting the trade-off between signal contrast and finite-separation distortion. It therefore leaves the length of a smooth curve unchanged when the curve is divided into increasingly fine segments, and minimising over curves yields the same intrinsic distance. For a regular embedding $\Phi=P/\sqrt{2k}$, the common local quadratic form is
\begin{equation}
 G_{ab}=\frac1{2k}\tr(\partial_a P\,\partial_b P)
 =-\frac12\,\partial_{x^a}\partial_{y^b}D_\zeta^2(x,y)\Big|_{y=x}.
\end{equation}
At finite separations $D_{\zeta}$ can differ from the intrinsic distance. A point-cloud estimate of the latter can use shortest paths made of local edges.

\subsection{Dimension, sectional curvature and sampling fluctuations}

In a neighbourhood of radius $h$, we form the matrix $L_{\mathrm{dist}}=-J_0[D_{\zeta}^2]J_0/2$, where $J_0=1_N-\mathbf 1\mathbf 1^T/N$. With exact chordal distances, double centring converts squared separations into inner products relative to the sample centroid. After division by $N$, variation within a well-sampled tangent plane gives eigenvalues of order $h^2$. Normal bending contributes at most $O(h^4)$, the same order as the perturbation from replacing $d_0^2$ by $D_{\zeta}^2$. The leading eigenspace therefore identifies the local dimension under the stated sampling assumptions \cite{r3,r4}.

The $n$ leading eigenpairs give local coordinates $z_i$. For orthonormal tangent directions $u,v$, choose weights with vanishing constant and linear moments and with quadratic moment
\begin{equation}
 \sum_i w_{uv,i}=0,\qquad \sum_i w_{uv,i}z_i=0,\qquad
 \sum_i w_{uv,i}z_i z_i^T=\frac{uv^T+vu^T}{2}.
\end{equation}
The moment conditions cancel the constant and linear contributions to the weighted embedding. The surviving second derivative measures bending through its normal component, the second fundamental form. Applying the Gauss equation to the inner products of these normal components gives the following estimator of sectional curvature:
\begin{equation}
 \widehat K(u,v)=4\big(w_{uu}^T L_{\mathrm{dist}} w_{vv}-w_{uv}^T L_{\mathrm{dist}} w_{uv}\big).
\end{equation}
Assume a $C^5$ embedding and a uniformly nondegenerate rescaled quadratic design. The weights satisfy $\sum_i|w_{uv,i}|=O(h^{-2})$. In true tangent graph coordinates $x_i$, expand $\Phi_i=\Phi_0+Ux_i+\mathcal B(x_i,x_i)/2+O(h^3)$ with $U$ an isometric frame. The tangent, mixed and normal covariance blocks have orders $h^2,h^3,h^4$. The spectral gap gives a principal-plane tilt $\theta=O(h)$. Aligning the tangent frames gives projection errors $O(h\theta^2)$ and $O(h^2\theta)$, both of order $h^3$.

Replacing the exact chordal distance by $D_{\zeta}$ changes the normalised Gram matrix by $O(h^4)$. For a fixed rescaled design, the $O(h^2)$ gap between tangent and normal eigenvalues gives an $O(h^2)$ change of the principal subspace. The square roots of the tangent eigenvalues change by $O(h^3)$ because their $O(h^4)$ perturbation is divided by a sum of square roots of order $h$. After alignment one still has $z_i=x_i+O(h^3)$. If the number of points grows as the radius shrinks, the argument needs a uniform pointwise estimate. The weighted sum then gives $\sum_i w_{uv,i}\Phi_i=\mathcal B(u,v)/2+O(h)$.

Let $Q(x)$ be an orthonormal frame with $P=QQ^T$. For $\delta=z_j-z_i$ set $\mathcal L(\delta)=(1-P_0)\partial_\delta Q(0)$. The singular values of $(1-P_i)Q_j=\mathcal L(\delta)+O(h^2)$ are the principal sines. Expansion of the logarithm gives
\begin{equation}
 D_\zeta^2-d_0^2=-\frac{b}{2k}\sum_\alpha s_\alpha^2+O(h^6)
 =-\frac{b}{2k}\tr\!\left[(\mathcal L(\delta)^T\mathcal L(\delta))^2\right]+O(h^5).
\end{equation}
Polarising the quartic bias gives a symmetric four-linear form $T$. The weights leave only the six assignments with two factors from each side of the displacement. Their contribution to each distance contraction is $6T(u,u,v,v)$. It cancels in the Gauss combination. Centring leaves the zero-sum weights unchanged. The remaining bias is $O(h^5)O(h^{-4})=O(h)$.

For two channels with $\zeta=0.25$ and radius $0.003$, the sphere, hyperbolic plane and flat plane give estimated curvatures $1.00019$, $-0.99970$ and $0.00024$, confirming that positive, negative and zero curvature are all recovered to $O(10^{-4})$ at fixed finite noise strength without taking $\zeta\to0$, directly verifying the cancellation of the quartic bias. Directional heat diffusion provides a related approach when a heat kernel is available \cite{r6}.

This calculation uses population mutual information. When only finitely many realisations are available, sample normalisation changes the tangent scale and the normal bending. Against the background of random-embedding limits \cite{r31,r32}, appendix~\ref{app:sample} calculates the expected pointwise curvature at finite sample size and exhibits intrinsically flat embeddings with arbitrarily large sampling variance. Appendix~\ref{app:tensor} shows that the equal-time transverse-traceless (TT) spectrum can have the infrared scaling of a massless field without determining its propagation law.

\section{Propagation geometry from unordered events}\label{sec:propagation}

We now use events without assigned coordinates or time order, separating the geometric identification of a time dimension from the determination of a time orientation. A static example illustrates the reversal ambiguity of a reconstructed clock. For dynamical data, a local differential relation gives the characteristic cone.

\subsection{Relational clock and orientation ambiguity}

Relational clocks and thermal time have been studied through conditional observables and automorphisms of the observable algebra \cite{pw,r18,r17}. Here the question is whether a collection of event correlations admits a consistent set of coordinates on one time line. Suppose the readings share a positive definite covariance $C_0\in\mathbb R^{d\times d}$ and their cross-covariances $C_{ij}$ are symmetric. We whiten the latter and define their principal angles and mean angles by
\begin{equation}
 T_{ij}=C_0^{-1/2}C_{ij}C_0^{-1/2},\qquad
 L_{ij}=\arccos T_{ij},\qquad
 d_{ij}=\frac1d\,\tr L_{ij}.
\end{equation}
The eigenvalues of $T_{ij}$ lie in $[-1,1]$. The principal matrix arccosine returns a phase difference along each eigendirection. Merge labels of zero distance and test whether $L_{ij}/d_{ij}$ equals a common positive definite matrix $\Omega$ for all $d_{ij}\ne0$. Next take an endpoint $l$ of a longest pair. With $\tau_i=d_{li}$, check $d_{ij}=|\tau_i-\tau_j|$.

These conditions are equivalent to $T_{ij}=\cos[\Omega(\tau_i-\tau_j)]$, with principal phase differences of magnitude at most $\pi$ and $\tr\Omega/d=1$. Physically, the eigenvalues of $\Omega$ are the normal-mode frequencies (normalised to unit mean frequency, fixing the clock unit), while the $\pi$ bound is the half-period aliasing horizon beyond which cosine folding prevents pairwise correlations from uniquely distinguishing time separations. This follows in the common eigenbasis. Exchanging the endpoints reverses the clock and preserves the correlations.

Local differential relations recover the characteristic cone without a common frequency basis, but retain the same reversal ambiguity.

\subsection{Local differential relations and two-probe calibration}

Equal-time correlations give spatial lengths. Cross-event data give access to propagation. Metric recovery from propagators and quantum detectors has been studied in refs.~\cite{r1,r15,r36}. We fit a local operator to smooth classical kernels. Contracting its highest-derivative coefficients with $k_a k_b$ gives the principal symbol, whose zero set determines the characteristic cone and conformal causal structure \cite{eps,hkm,r8}. Suppose two centred Gaussian probes on the same background with a common unknown potential satisfy
\begin{equation}\label{probe_eq}
 (\Box_g-V-\mu_j^2)\phi_j=0,\qquad j=1,2,\qquad \mu_1^2\ne\mu_2^2 .
\end{equation}
Write $f_j=\phi_j/\sigma_j$ with $\sigma_j^2=\E\phi_j^2>0$. In a window of positive correlations, mutual information gives the normalised kernel
\begin{equation}
 C_j(x,y)=\sqrt{1-e^{-2I_j(x;y)}}=\E[f_j(x)f_j(y)].
\end{equation}
The positive component connected to the diagonal provides an operational sign choice when only mutual information is available. For a fixed reference $y$, join nearby events by short edges, retain the vertices with $I_j(x;y)>I_*>0$, and follow the component containing $y$. The argument uses dense sampling and edges short enough to avoid skipping a region where the correlation vanishes. Independently measured signs allow a wider choice of windows. In a nondegenerate patch, the two kernel Gram embeddings supply the temporary coordinates by the same construction as in section~\ref{sec:space}.

At $x$, place the kernel and all independent first and second derivatives into one column per reference event. The matrix has $p=1+d_{\mathrm{st}}+d_{\mathrm{st}}(d_{\mathrm{st}}+1)/2$ rows, each associated with a coefficient of the differential operator. A vector in the left null space gives a linear combination of these rows that vanishes for every reference. Rank $p-1$ leaves a single such direction and determines the coefficients up to a nonzero common factor:
\begin{equation}\label{null_rel}
 (A^{ab}\partial_a\partial_b+b_j^a\partial_a+c_j)C_j(x,y_\alpha)=0 .
\end{equation}
Off-diagonal entries of $A^{ab}$ are half the coefficients of mixed derivatives. If the relation holds for all references, its residual is orthogonal to the closed span of the field values. Mean-square differentiability places the residual in that span, so it vanishes in mean square \cite{r14}; recovering an unknown second-order operator from multiple solutions up to gauge is also studied in elliptic internal-data inverse problems \cite{bu}. Removing the components along $f_j$ and its first derivatives gives the spherical second fundamental form $\mathcal B_{ab}$. In a regular chart the projected condition is $A^{ab}\mathcal B_{ab}=0$, with the lower-order coefficients accounting for the removed components.

The principal symbol transforms tensorially up to an overall scale, so its zero set can be compared across coordinate charts. To see what its signature means for prediction, freeze the principal coefficients at a point and choose a noncharacteristic normal. Eliminating the mixed terms and normalising the normal coefficient gives $-\omega^2+B^{ij}k_i k_j$. If $B(v,v)<0$, a Fourier mode along the unit direction $v$ is amplified over interval $L$ by $G_\kappa=\exp[\kappa L\sqrt{-B(v,v)}]$. To keep the final error within $\epsilon$, a codeword for an initial amplitude in a unit interval can cover at most $2\epsilon/G_\kappa$. Hence the required bit count grows at least as $\kappa L\sqrt{-B(v,v)}/\ln 2+\log_2(1/\epsilon)+O(1)$. Requiring a normal that allows unrestricted high-frequency initial data without this exponential amplification selects a Lorentzian signature, up to overall sign. This local test leaves global well-posedness and the orientation of time to be determined separately \cite{r7,r8,r16,r13}. Thus propagation identifies the time dimension geometrically, whereas fixing a time orientation requires statistical conditions on records and information return, to which we turn in section~\ref{sec:records}.

A local conformal rescaling preserves the cone and changes proper distances. For one massless probe with $V=0$ in four dimensions, let $\tilde g=\Omega^2g$ with $\Box_g\Omega=0$. Then $\tilde\Box(\phi/\Omega)=\Omega^{-3}\Box_g\phi$ and the normalised kernel is invariant. For two different masses, put both principal parts in the same normalisation $A^{ab}=\lambda g^{ab}$ with $\lambda>0$. Write $b_0^a,c_0$ for the lower-order coefficients of $\lambda(\Box_g-V)$. Substitution of $\phi_j=e^{u_j}f_j$ with $u_j=\ln\sigma_j$ gives
\begin{align}
 b_j^a&=b_0^a+2A^{ab}\partial_b u_j,\\
 c_j&=c_0-\lambda\mu_j^2+b_0^a\partial_a u_j
 +A^{ab}(\partial_a\partial_b u_j+\partial_a u_j\partial_b u_j).
\end{align}
The two first-order coefficients differ by a gradient of the relative local gain. Thus $r_a=(A^{-1})_{ab}(b_2^b-b_1^b)/2=\partial_a(u_2-u_1)$ must have vanishing local curl: a nonzero curl would signal that the two probes do not share a common background metric and potential, providing a consistency test on the fitted operators. In the two zeroth-order equations, the unknown common terms cancel on subtraction. Expressing the remaining gain derivatives through $r_a$ gives
\begin{equation}\label{metric}
 \lambda=\frac{c_1-c_2+A^{ab}\partial_a r_b
 +\frac12(b_1^a+b_2^a)r_a}{\mu_2^2-\mu_1^2},\qquad
 g_{ab}=\lambda(A^{-1})_{ab}.
\end{equation}
The mass-squared difference sets the physical scale through the contrast in the two probes' dispersion relations; as $\mu_2^2\to\mu_1^2$, both probes respond identically to conformal rescaling and the scale degeneracy cannot be broken. The derivative $\partial_a r_b$ can amplify errors in the fitted coefficients, especially at small singular-value gaps.

\subsection{Synthetic tests on dynamical backgrounds}

First consider a homogeneous, anisotropic metric with a shift,
\begin{equation}
 \dd s^2=-\dd t^2+\sum_{i=1}^3 e^{2h_i t+d_i t^2}(\dd x^i+\beta^i\dd t)^2 .
\end{equation}
We set $h=(0.32,-0.13,0.18)$, $d=(0.08,0.06,-0.055)$ and $\beta=(0.35,-0.20,0.16)$. The opposite signs of $h_i$ give anisotropic expansion along two axes and contraction along the third, nonzero $d_i$ make the expansion rates time-dependent, and the constant shift tests a nondiagonal chart. The probes have masses 0.55 and 1.45, and each uses 40 independent Gaussian weights for standing waves. Only mutual information and the masses enter the fit. Known coordinates are used afterwards for tensor alignment. Table~\ref{tab:inverse} gives the results at $t=0.12$; across every row, the metric error exceeds the cone error by roughly two orders of magnitude because fixing the absolute scale $\lambda$ via eq.~\eqref{metric} requires differentiating the fitted first-order coefficients ($\partial_a r_b$), making proper distances inherently more sensitive than the causal cone to truncation and sampling noise.

\begin{table}[htbp]\centering\small
\caption{Anisotropic example. The cone error is the Frobenius distance between the two unit-normalised metrics. The metric error is relative. Each finite-sample row uses one realisation.}\label{tab:inverse}
\begin{tabular}{cccc}\toprule
Radius & Samples & Cone error & Metric error\\\midrule
0.075 & Population & $5.7\times10^{-6}$ & $2.8\times10^{-4}$\\
0.045 & Population & $4.2\times10^{-7}$ & $3.6\times10^{-5}$\\
0.025 & Population & $2.1\times10^{-8}$ & $3.2\times10^{-6}$\\
0.025 & 20 & $3.1\times10^{-8}$ & $1.7\times10^{-5}$\\
0.025 & 65 & $1.7\times10^{-8}$ & $3.8\times10^{-6}$\\\bottomrule
\end{tabular}
\end{table}

In four dimensions a unique local relation requires rank 14. Centring 12 samples gives rank at most 11, leaving at least four independent left null directions. For population data at radius 0.025, the ratio of the smallest to the second-smallest singular value is at most $1.6\times10^{-7}$ across the two probes. To test the fitted relation on additional references, we determine the coefficients from the first 60 columns and compute residuals on the remaining 30. The residuals, normalised by the second-smallest singular value of the test matrix, are $2.34\times10^{-8}$ and $4.59\times10^{-7}$. The chart itself uses all references. An elliptic control with $\Delta\phi=\mu^2\phi$ gives four eigenvalues of the same sign. An unconstrained cosine control can give a Lorentzian signature, but its singular-value ratio of 0.73 cannot isolate a unique operator.

The Bianchi I test also illustrates the difference between recovering a metric and differentiating it. Although a smaller window improves the local metric estimate, a direct curvature reconstruction from the unlabelled cloud can become less stable. At radii $0.060$ and $0.035$, the inferred scalar curvatures are $0.46745$ and $0.61669$, respectively, for a true value of $0.46834$. The comparison shows the sensitivity of the derivative estimate to window size.

For a spatially varying example, let $g=F\eta$ with Minkowski metric $\eta$, $F=1+0.4t+0.65x>0$ and the four-dimensional conformal coupling $V=R/6$, which cleanly separates mass-induced scale breaking from curvature-potential mixing. With $\chi_j=\sqrt F\,\phi_j$, conformal covariance gives $(\Box_\eta-\mu_j^2F)\chi_j=0$. Decompose $\chi_j$ into Fourier modes in $y,z$ and define $K^2=k_x^2+k_y^2+k_z^2$. The remaining factors satisfy
\begin{equation}
 T''+[K^2+\mu_j^2(1+0.4t)]T=0,\qquad
 X''+(k_x^2-0.65\mu_j^2x)X=0 .
\end{equation}
Each probe uses 40 independent Gaussian coefficients. At $t=0.12$, $y=z=0$, reducing the radius from 0.06 to 0.025 changes the relative error from $4.63\times10^{-5}$ to $1.58\times10^{-6}$ at $x=-0.12$, and from $9.58\times10^{-5}$ to $2.97\times10^{-6}$ at $x=0.12$. This tests a varying scale with a fixed coordinate cone.

\section{Local deformations and gravitational backreaction}\label{sec:gravity}

The propagation reconstruction of section~\ref{sec:propagation} applies on a given background. A direct coupling of the positive information metric $G_{ab}$ to $g_{ab}$ through $S_0=\tfrac12\int\sqrt{|g|}\,g^{ab}G_{ab}\,\dd^{d_{\mathrm{st}}}x$ illustrates why another input is needed. Varying the inverse metric gives $G_{ab}-g_{ab}g^{cd}G_{cd}/2=0$. In more than two dimensions this forces $G_{ab}=0$. In two dimensions it requires a positive metric proportional to a Lorentzian one. We introduce independent canonical geometric variables and impose consistency of hypersurface deformations.

\subsection{Scalar commutator and gravitational closure}

The source is distinct from the test probes. Use the Arnowitt--Deser--Misner (ADM) decomposition \cite{adm} on a spacelike slice without boundary contributions. Let $\gamma_{ij}$ be the spatial metric, $\gamma$ its determinant and $p$ the scalar momentum density. The lapse $N(x)$ specifies the normal advance. Minimal coupling gives $\delta_N X=\{X,H[N]\}$ with
\begin{equation}
 \delta_N\phi=\frac{Np}{\sqrt\gamma},\qquad
 \delta_N p=\partial_i\!\left(N\sqrt\gamma\,\gamma^{ij}\partial_j\phi\right)
 -N\sqrt\gamma\,\mu^2\phi .
\end{equation}
Assume $\delta_N\gamma_{ij}=NV_{ij}$, where $V_{ij}$ depends on neither $N$ nor its derivatives. In the commutator $\delta_M\delta_N-\delta_N\delta_M$, the mass term and the terms from varying the metric are proportional to $MN$ and cancel upon antisymmetrisation. The terms in which a spatial derivative acts on a lapse survive and give a spatial diffeomorphism,
\begin{equation}
 [\delta_M,\delta_N]\phi=\xi^i\partial_i\phi,\qquad
 [\delta_M,\delta_N]p=\partial_i(\xi^i p),\qquad
 \xi^i=\gamma^{ij}(N\partial_j M-M\partial_j N).
\end{equation}
This moves both endpoints of a two-point kernel. Purely geometric generators are invisible in the matter commutator. We therefore impose the same hypersurface-deformation representation on $(\gamma_{ij},\pi^{ij})$ \cite{hkt,r9,r10}.

Write $P^{ij}=\pi^{ij}/\sqrt\gamma$ and $P=\gamma_{ij}P^{ij}$. First take a generator quadratic in momenta and linear in spatial scalar curvature,
\begin{equation}
 H_g[N]=\int\dd^3x\,N\sqrt\gamma\left[
 \alpha(P_{ij}P^{ij}-\eta P^2)-\beta\,{}^{(3)}R+c\right].
\end{equation}
The mixed matter and geometry brackets cancel because the matter Hamiltonian has no metric derivatives. Curvature variation generates derivatives of the lapse. Contracting with the momentum derivative and integrating by parts gives
\begin{equation}
 \{H_g[N],H_g[M]\}=\alpha\beta\int\dd^3x\sqrt\gamma\,\xi_j
 \big[-2\nabla_i P^{ij}+2(1-2\eta)\nabla^j P\big].
\end{equation}
Off-shell closure requires the bracket identity on arbitrary allowed canonical data, before the constraints or equations of motion are imposed. We therefore compare the coefficients in the bracket with those in $\mathfrak D_g[\xi]=-2\int\dd^3x\sqrt\gamma\,\xi_j\nabla_iP^{ij}$. This gives $\alpha\beta=1$ and $\eta=1/2$, while spatial covariance gives the remaining brackets. Appendix~\ref{app:closure} obtains the same generator in a broader restricted class where the momentum and curvature dependence are not prescribed in advance.

The trace direction of the kinetic form is negative, since $P_{ij}P^{ij}-P^2/2=P_{ij}^{\mathrm{TF}}P_{\mathrm{TF}}^{ij}-P^2/6$, where TF denotes trace-free. A regular identifiable Fisher metric is positive \cite{amari}. Our argument uses the undeformed algebra and the assumptions in appendix~\ref{app:closure} \cite{hkt,r11}. For the examples, we take $\alpha=2$, $\beta=1/2$, and $c=0$. We check the bracket on a flat three-torus with variation along one $2\pi$-periodic coordinate $x$ sampled at 128 points. The other directions have unit integrated volume. To test off-shell closure on a generic inhomogeneous configuration---where neither the slice shift $\xi^i$ nor the trace gradient $\nabla^j P$ vanishes by symmetry and the matter-geometry cross brackets are also active---we take $N=1+0.3\sin x$, $M=0.4\cos x+\sin 2x$, diagonal momenta $(0.5\sin 2x,0.35\cos x,-0.12\sin x)$, scalar $0.8\sin x$ and momentum $0.2+0.3\cos x$. The absolute residual is $1.8\times10^{-15}$ at $(\eta,\alpha\beta)=(1/2,1)$ and jumps to $14.44$ at $(0,1)$. The machine-precision agreement at $\eta=1/2$ confirms exact off-shell closure, whereas the large residual at $\eta=0$ (a purely positive-definite kinetic form without the negative trace term) shows that the negative trace sign of the DeWitt supermetric is rigidly enforced by hypersurface-deformation consistency.

\subsection{Second moments on a shared metric}

A smooth finite-rank ensemble, or a limit with convergent coincident derivatives, defines the stress tensor. For the centred canonical vector $z=(\phi,p)^T$, write $\Sigma=\E[zz^T]$. Quadratic observables $F_{\mathsf U}=\tr(\mathsf U\Sigma)/2$ inherit the Lie--Poisson bracket \cite{r24}
\begin{equation}
 \{F_{\mathsf U},F_{\mathsf V}\}_m=\frac12\tr\big[(\mathsf U J\mathsf V-\mathsf V J\mathsf U)\Sigma\big].
\end{equation}
Here $J$ is the standard symplectic matrix. This bracket acts directly on second moments. Adding the canonical metric bracket and writing $F_K$ for the full matter generator and $\cH$ for the total Hamiltonian gives
\begin{equation}
 \dot\Sigma=JK\Sigma+\Sigma(JK)^T,\qquad
 \dot\gamma_{ij}=\frac{\delta\cH}{\delta\pi^{ij}},\qquad
 \dot\pi^{ij}=-\frac{\delta\cH}{\delta\gamma_{ij}}.
\end{equation}
The coupling acts in both directions. The metric determines the kernel $K$ that evolves $\Sigma$, while variation of the ensemble-averaged matter energy contributes to $\dot\pi^{ij}$. To see the matter interpretation at finite rank, decompose $\Sigma=\sum_s v_s v_s^T$ and propagate each column by the linear scalar equation on the same geometry. Since the stress is quadratic in the scalar variables, the individual stresses add and give the classical multifield system
\begin{equation}
 G_{\mu\nu}=\E[T_{\mu\nu}].
\end{equation}
Along a self-consistent solution, the covariance evolves as $\Sigma(t)=S(t)\Sigma_0 S(t)^T$ with $S(t)$ symplectic. This preserves positivity and, in finite dimension, the determinant. The fine-grained entropy of a nonsingular Gaussian stays constant. The shared metric has an exact multifield interpretation. An average over distinct spacetime solutions would involve the nonlinearity of the Einstein tensor and identification of events across metrics. Cosmological averaging can generate additional terms \cite{buch}, and stochastic gravity includes a stress noise kernel \cite{hu}. Neither correction enters our model.

\section{Matter covariance from curvature histories}\label{sec:inverse}

Rainich-type methods use curvature to constrain the allowed matter source \cite{rain,mw,r43}, while moment hierarchies describe the interplay of two-point functions and backreaction in semiclassical cosmology \cite{r42,r47}. In our model, the source has a single comoving wavenumber shell, so it satisfies both the spacetime wave equation and $(\nabla_{\bm x}^2+k^2)\phi=0$ on each flat slice. Their principal parts are independent, and that independence persists under nonvanishing local normalisation. The four-dimensional data matrix therefore has rank at most $15-2=13$ even if the shell contains a continuum of directions. The joint reconstruction uses independent broadband probes to meet the rank-14 condition of section~\ref{sec:propagation}.

\subsection{Forward evolution of a single shell}

Consider spatially flat FLRW spacetime with $\dd s^2=-\dd t^2+a^2(t)\dd\bm x^2$, $a>0$ and $H=\dot a/a$. The massless source is statistically homogeneous and isotropic. Its comoving modes have unit wavenumber magnitude, with normalised direction weights and independent sine and cosine amplitudes of equal covariance. A shell fixes the wavelength while allowing different directions. Isotropic averaging gives an isotropic stress. For a representative real amplitude $q$ and momentum $p=a^3\dot q$ define
\begin{equation}
 A=\E[q^2],\qquad B=\E[qp],\qquad D=\E[p^2],\qquad \Delta=AD-B^2 .
\end{equation}
Hereafter $A,B,D$ are the single-mode covariance entries. From $\dot q=p/a^3$ and $\dot p=-aq$ we obtain
\begin{equation}\label{mom}
 \dot A=\frac{2B}{a^3},\qquad \dot B=\frac{D}{a^3}-aA,\qquad \dot D=-2aB .
\end{equation}
Write $X=D/a^6$ and $Y=A/a^2$ for twice the kinetic and gradient energy densities. The isotropic gradient contribution to pressure carries the factor $1/3$. The stress and Friedmann equations then read
\begin{align}
 \rho&=\frac{X+Y}{2},\qquad p_{\mathrm{iso}}=\frac{X-Y/3}{2},\\
 3H^2&=\rho,\qquad \dot H=-\frac12\!\left(X+\frac{Y}{3}\right),\qquad \dot a=aH .\label{fried}
\end{align}
Equation~\eqref{mom} gives $\dot X=-6HX-2B/a^5$ and $\dot Y=-2HY+2B/a^5$. Thus $B$ controls exchange between the two energies while their sum obeys $\dot\rho=-3H(\rho+p_{\mathrm{iso}})$. Both $3H^2-\rho$ and $\Delta$ are conserved.

\subsection{Curvature inversion and positivity}

The energy density determines $X+Y$. The scalar curvature $R=6(\dot H+2H^2)$ distinguishes the two contributions. Equations~\eqref{fried} and the energy exchange give
\begin{equation}
 R=Y-X,\qquad
 W\equiv\dot R-12H^3+4HR=\frac{4B}{a^5}.
\end{equation}
These two relations separate the information carried by the successive curvature derivatives. At fixed total energy, $R$ gives the imbalance between gradient and kinetic energy, and $W$ gives the cross-covariance that controls energy exchange. Once the comoving scale and time orientation have been fixed, these observables determine the covariance entries:
\begin{equation}\label{inverse}
 A=a^2\!\left(3H^2+\frac{R}{2}\right),\qquad
 D=a^6\!\left(3H^2-\frac{R}{2}\right),\qquad
 B=\frac14 a^5 W .
\end{equation}
For given $a>0$, a positive semidefinite covariance realises $(H,R,\dot R)$ if and only if
\begin{equation}\label{region}
 R^2+\frac14 a^2 W^2\le 36H^4 .
\end{equation}
A covariance of this form must have $\Delta=AD-B^2\ge0$. Conversely the inequality implies $|R|\le6H^2$, so both diagonal entries are nonnegative and the determinant is nonnegative. Physically, the endpoints $R=-6H^2$ and $R=+6H^2$ correspond to pure kinetic domination (stiff equation of state $w=+1$) and pure gradient domination ($w=-1/3$), respectively; a nonzero energy-exchange rate $W$ requires both components to be simultaneously present and therefore narrows the admissible curvature to the disc in eq.~\eqref{region}. A centred Gaussian with these moments therefore exists, with a nonsingular density in the strictly positive case. For non-Gaussian sources the same geometry still determines the second moments. When $\Delta>0$, the Gaussian mutual information is
\begin{equation}
 I(q;p)=-\frac12\ln\!\left(1-\frac{a^2W^2}{16(9H^4-R^2/4)}\right).
\end{equation}
The sign of $W$ also determines the sign of the cross-covariance.

Restore a general comoving wavenumber $k>0$. Its physical wavenumber is $k_{\mathrm{phys}}=k/a$, and its physical wavelength is $2\pi/k_{\mathrm{phys}}$. Now $Y=k_{\mathrm{phys}}^2 A$ and $W=4k^2B/a^5$, so
\begin{align}
 A&=(3H^2+R/2)/k_{\mathrm{phys}}^2,\quad
 D=a^6(3H^2-R/2),\quad B=a^3W/(4k_{\mathrm{phys}}^2),\\
 R^2+\frac{W^2}{4k_{\mathrm{phys}}^2}&\le36H^4,\qquad
 \frac{B^2}{AD}=\frac{W^2}{16 k_{\mathrm{phys}}^2(9H^4-R^2/4)} .
\end{align}
The rescaling $a\mapsto\lambda a$, $k\mapsto\lambda k$ preserves $k_{\mathrm{phys}}$ and the correlation coefficient. Momentum density uses the corresponding volume convention. Instantaneous geometry without a wavelength generally gives only a bound, for example $k_{\mathrm{phys}}\ge |W|/(2\sqrt{36H^4-R^2})$ when $36H^4>R^2$. Additional time derivatives can calibrate the scale in a reversible model. When $R\ne0$, $\dd(a^5W)/\dd t=4k^2\dot B=-4k^2a^3R$ implies $k_{\mathrm{phys}}^2=-(\dot W+5HW)/(4R)$. An unknown damping rate adds $\Gamma W$ to the numerator. Below we return to $k=1$.

In the reversible model, $\dot B=-a^3R$ eliminates the matter variables and gives
\begin{equation}\label{pure}
 \dot a=aH,\qquad \dot H=\frac{R}{6}-2H^2,\qquad
 \frac{\dd}{\dd t}(a^5 W)=-4a^3 R .
\end{equation}
Differentiating the inverse map recovers the three covariance equations on the positive domain. Thus the initial-value formulations are equivalent there. Their conserved determinant is
\begin{equation}\label{geomd}
 \cD\equiv a^8\!\left(9H^4-\frac{R^2}{4}\right)-\frac{a^{10}W^2}{16}=\Delta .
\end{equation}
The higher metric derivatives retain the eliminated matter initial data. The order of this closed system depends on the chosen matter spectrum.

\subsection{Geometric separation of equal-entropy states}

Take $a_0=A_0=D_0=1$, $H_0=1/\sqrt3$ and $B_0=\pm r$ with $0<r<1$. The two Gaussian states have the same marginal and joint entropies, mutual information $-\ln(1-r^2)/2$, stress tensor, spatial metric and extrinsic curvature. Use $\delta$ for the difference between the positive and negative branches. Both have $R_0=0$, but $\delta\dot R=8r$ and $\delta\ddot H=4r/3$. Differentiating $\dot a=aH$ twice gives
\begin{equation}
 \delta a(t)=\frac{2r}{9}\,t^3+O(t^4).
\end{equation}
Both solutions start on the expanding branch. Full time reversal also reverses $H$. This comparison detects the direction of energy exchange, while the thermodynamic arrow requires an additional statistical condition.

For $r=0.75$ we integrate both the covariance system and the geometric reduction with fourth-order Runge--Kutta. We advance $H$ independently of the constraint. At $t=0.001$, $\delta a/t^3=0.16645$. The limiting value is $1/6$. At $t=3$ the scale factors are 2.41433 and 2.03131: the positive-correlation branch initially transfers energy from the stiffer kinetic component into the lower-pressure gradient component, reducing deceleration and yielding faster expansion. Table~\ref{tab:rk} gives maximum errors. Freezing $a$ only in the field equation increases the constraint residual to 0.112 and 0.123, as expected from violating stress conservation.

\begin{table}[htbp]\centering\small
\caption{Fourth-order convergence on $[0,3]$. The first two errors are the Friedmann constraint and determinant drift. The last two compare geometric inversion with direct evolution.}\label{tab:rk}
\begin{tabular}{ccccc}\toprule
Steps & $|3H^2-\rho|$ & $|\Delta-\Delta_0|$ & $|B_{\mathrm{rec}}-B|$ & $|D_{\mathrm{rec}}-D|$\\\midrule
240 & $6.58\times10^{-9}$ & $6.68\times10^{-10}$ & $7.84\times10^{-8}$ & $3.80\times10^{-7}$\\
480 & $4.12\times10^{-10}$ & $4.45\times10^{-11}$ & $4.77\times10^{-9}$ & $2.28\times10^{-8}$\\
960 & $2.58\times10^{-11}$ & $2.88\times10^{-12}$ & $2.94\times10^{-10}$ & $1.40\times10^{-9}$\\\bottomrule
\end{tabular}
\end{table}

With 3840 steps, the maximum errors in $A,B,D$ are below $6\times10^{-12}$. This comparison integrates curvature variables directly. Appendix~\ref{app:gowdy} gives an independent inhomogeneous example with a third-order separation in the proper longitudinal circumference.

\subsection{Probe reconstruction and source inversion on one background}

On each evolving background we propagate the two broadband probes of section~\ref{sec:propagation}, with their backreaction neglected. Their mode amplitudes obey $\ddot u+3H\dot u+(\mu_j^2+|\bm k|^2/a^2)u=0$. At 21 equally spaced query times on $[0.25,1.05]$, each window supplies the population mutual information for 520 local events and 90 references. The first inverse step estimates the metric using these data without event coordinates, as in eq.~\eqref{metric}. To compare estimates between windows, we use the simulator's Jacobians and comoving proper time, then extract $a_{\mathrm{rec}}^2=\sum_i g_{ii}/3$. A Chebyshev fit of $\ln a_{\mathrm{rec}}$ supplies the first three time derivatives needed to reconstruct $B$ through eq.~\eqref{inverse} at the midpoint $t=0.65$. This protocol isolates the error from metric reconstruction and differentiation when the alignment between windows is provided externally.

\begin{table}[htbp]\centering\small
\caption{Two-step inversion on the same background. The metric error is the maximum relative error over the windows. The last three columns give the reconstructed cross-covariance for different fit degrees; when the true $B$ is near zero, third-order differentiation can amplify small metric errors enough to flip its inferred sign.}\label{tab:bridge}
\begin{tabular}{ccccrrr}\toprule
$B_0$ & Radius & Metric error & Exact $B$ & Degree 6 & Degree 8 & Degree 10\\\midrule
$+0.75$ &0.040&$6.70\times10^{-5}$&0.00786&$-0.02163$&$-0.01124$&0.02407\\
$+0.75$ &0.025&$1.03\times10^{-5}$&0.00786&$-0.00379$&0.00572&0.01075\\
$-0.75$ &0.040&$5.89\times10^{-5}$&$-0.61644$&$-0.62230$&$-0.61838$&$-0.58098$\\
$-0.75$ &0.025&$9.16\times10^{-6}$&$-0.61644$&$-0.61982$&$-0.61699$&$-0.61155$\\\bottomrule
\end{tabular}
\end{table}
Table~\ref{tab:bridge} illustrates why the metric error alone does not quantify the reliability of the recovered matter state. When the true cross-covariance is close to zero, third derivatives can amplify a small metric error enough to change its inferred sign. Comparing the windows and fit degrees also shows that increasing the polynomial degree does not consistently reduce this error. Exact identification from geometric data and stable estimation from discrete measurements are therefore distinct requirements.

\section{Reversible records and the arrow of time}\label{sec:records}

The fine-grained Gaussian entropy is constant under the reversible coupled evolution because $\Delta=\cD$ is conserved. We compare two ways of restricting access to information about the field. Reading only the marginals leaves correlations in the field dynamics, where they can still affect later observations. In the second protocol, the field interacts with external records that are removed after use. The fate of the correlations can then be followed explicitly.

\subsection{Passive coarse graining and correlation return}

With the canonical phase-space measure the fine-grained entropy is $\ln(2\pi e)+\ln\Delta/2$. If each observation retains the marginal densities of $q$ and $p$, the sum of their entropies is $S_{\mathrm{obs}}=\ln(2\pi e)+\ln(AD)/2$. Its rate is
\begin{equation}
 \dot S_{\mathrm{obs}}=\frac{B}{AD}\!\left(\frac{D}{a^3}-aA\right).
\end{equation}
The rate can have either sign. For the initial data of section~\ref{sec:inverse} at $r=0$, the gain in marginal entropy reaches $0.39435$ near $t=2.349$ and falls to $0.33989$ by $t=3$. The unobserved correlations remain part of the joint distribution and can influence the subsequent marginals, even though each measurement reports only the latter. A related distinction between the chosen coarse graining and the dynamics of the full state arises in studies of primordial decoherence \cite{r45,r21}.

We introduce independent binary records $E\in\{+1,-1\}$ and let the visible variable $Z=(q,p)$ interact with them in sequence through
\begin{equation}
 (q,p,E)\longmapsto (Z',E)=(q,Ep,E).
\end{equation}
The update is motivated by energy-conserving velocity flips and repeated-interaction models \cite{r29,r49,r44}. It is its own inverse and has unit absolute Jacobian, so the entropy of the joint field-record state is conserved. The values of $q^2$ and $p^2$ are unchanged for every realisation, which also keeps the energy density and pressure continuous across the update. Since the record itself retains its marginal distribution, the change in visible entropy is fixed by the change in mutual information:
\begin{equation}\label{balance}
 h(Z')-h(Z)=I(Z';E)-I(Z;E).
\end{equation}
Here $h$ denotes differential entropy and $I$ mutual information. Related entropy balances expressed in terms of system-environment correlations are discussed in refs.~\cite{r30,r48}. For an independent incoming record, $I(Z;E)=0$, so the increase of visible entropy equals the mutual information established with that record. A reused record may already be correlated with the field. Applying the inverse sequence uses precisely those correlations to reduce the visible entropy. The choice of independent incoming records is therefore a statistical boundary condition that fixes the direction of the entropy increase \cite{r46}.

For a density $f(q,p)$ let $f^-(q,p)=f(q,-p)$. With flip probability $u$ the updated marginal is $(1-u)f+u f^-$. At $u=1/2$ it loses the odd part in $p$. For $0<u<1/2$ the odd part shrinks by $1-2u$, and the inverse generally fails to preserve positivity on the set of all densities.

The flip reverses the sign of $\dd q\wedge\dd p$, so it is anti-symplectic on the visible canonical pair. In a quantum description, a unitary cannot fix $q$ and change the sign of $p$ while preserving their canonical commutator. The instantaneous update of a single Fourier mode is also spatially nonlocal. The construction provides a reversible measure-preserving update for the homogeneous model. Statistical homogeneity can be maintained by using the same sign for the sine and cosine components of each wavevector. When they share a record, the following entropy balance refers to a representative real mode rather than to a sum of marginal entropies.

\subsection{Continuous limit and two entropy measures}

To take the continuous limit of the repeated interactions \cite{r44}, let the probability of a flip during $\dd t$ be $\Gamma\dd t/2+o(\dd t)$, with $\Gamma\ge0$. Every incoming record is independently prepared, so the density after one step supplies the full visible input to the next step. Combining the probabilities of a flip and no flip with the Hamiltonian transport gives the Liouville equation
\begin{equation}
 \partial_t f+\frac{p}{a^3}\partial_q f-aq\,\partial_p f
 =\frac{\Gamma}{2}(f^--f).
\end{equation}
For the entropy calculation, take a smooth, strictly positive initial density invariant under $(q,p)\mapsto(-q,-p)$. Both terms in the evolution preserve this symmetry, so the means stay zero. Assume that the relevant integrals and their derivatives exist and that the entropy flux at infinity vanishes. Under these conditions the canonical transport preserves differential entropy, while the reflection contribution can be symmetrised under $p\mapsto-p$. This gives
\begin{equation}\label{h}
 \dot h(f)=\frac{\Gamma}{4}\int (f-f^-)\ln\!\frac{f}{f^-}\,\dd q\,\dd p\ge0 .
\end{equation}
For $\Gamma>0$, equality holds exactly when $f=f^-$ almost everywhere.

The reflection changes $qp$ but preserves $q^2$ and $p^2$. The exact moment equations are
\begin{equation}
 \dot A=\frac{2B}{a^3},\qquad
 \dot B=\frac{D}{a^3}-aA-\Gamma B,\qquad
 \dot D=-2aB .
\end{equation}
The continuity and Friedmann equations still hold, since $\dot X,\dot Y$ are unchanged in form. The maximum entropy at the given covariance is the Gaussian entropy $S_2=\ln(2\pi e)+\ln\Delta/2$. Using $\dot\Delta=2\Gamma B^2$ gives
\begin{equation}\label{s2}
 \dot S_2=\frac{\Gamma B^2}{\Delta}\ge0 .
\end{equation}
The difference $S_2-h(f)$ is the Kullback--Leibler divergence from $f$ to the Gaussian with the same covariance. A distribution can have $B=0$ and still possess higher odd moments in $p$. The two entropy laws therefore have different equality conditions. If $M_{22}=\E[q^2p^2]$ is finite and nonzero, the inequality $(x-y)\ln(x/y)\ge 2(x-y)^2/(x+y)$ and Cauchy--Schwarz give
\begin{equation}
 (2B)^2=\left[\int qp\,(f-f^-)\,\dd q\,\dd p\right]^2
 \le 2M_{22}\int\frac{(f-f^-)^2}{f+f^-}\,\dd q\,\dd p
 \implies \dot h(f)\ge\frac{\Gamma B^2}{M_{22}}.
\end{equation}
This bound uses a fourth moment and illustrates the information missing from a geometric readout of second moments. Bounds on irreversibility from limited observations have also been studied through waiting-time statistics and multitime correlations \cite{sd,r20,r19}.

\subsection{Geometric entropy readout and reversal test}

The reconstruction of section~\ref{sec:inverse} uses the equations for $\dot A,\dot D$ and the Friedmann system. It survives the energy-conserving update. Substituting the modified $\dot B$ gives
\begin{align}
 \frac{\dd}{\dd t}(a^5 W)+4a^3 R&=-\Gamma a^5 W,\\
 \dot{\cD}&=\frac{\Gamma}{8}\,a^{10} W^2\ge0,\\
 \dot S_2&=\frac{\Gamma a^2 W^2}{144H^4-4R^2-a^2 W^2}.\label{arrow}
\end{align}
The determinant in eq.~\eqref{geomd} therefore becomes nondecreasing. Wherever it is positive and strictly increasing, $\tfrac12\ln(\cD/\cD_0)$ gives a parameter oriented along the coarse-grained evolution. The first equation of the system also lets us infer $\Gamma$ when $W\ne0$. Under a reversal of proper time, $H$ and $W$ change sign, while $\cD$ is even and its derivative is odd. The orientation thus works on either an expanding or a contracting branch, with its direction fixed by the independent-record condition. When $\Gamma=0$, $\cD$ is constant. The Weyl tensor vanishes in our model, whereas gravitational entropy diagnostics based on Weyl curvature address other geometrical settings \cite{pen,r33}.

In the discrete test, we set $a=A=D=1$, $B=0$ and $H=1/\sqrt3$, and introduce an unbiased record every 0.6 units of proper time. Five interactions generate 32 conditional Gaussian branches. We integrate the logarithm of the full mixture density against each branch and average over the records. Two-dimensional Gauss--Hermite quadrature with 64 and 96 nodes per dimension gives cumulative gains that agree within $1.7\times10^{-7}$. Table~\ref{tab:records} compares the entropy of the mixture with the maximum entropy at its covariance. Both grow monotonically, with $S_2-S_{2,0}$ strictly exceeding $h(f)-h(f_0)$ by a widening margin: repeated reflections accumulate non-Gaussianity (increasing the KL divergence), and the geometric monotone $\cD$ directly tracks the Gaussian upper bound $S_2$ rather than the fine-grained mixture entropy $h(f)$.

\begin{table}[htbp]\centering\small
\caption{Cumulative entropy gains in nats for unbiased records. The first row uses the full 32-branch mixture at the final step and the second uses its covariance; the growing gap between them measures the non-Gaussian relative entropy generated by repeated reflections.}\label{tab:records}
\begin{tabular}{lrrrrr}\toprule
Number of records & 1 & 2 & 3 & 4 & 5\\\midrule
$h(f)-h(f_0)$ & 0.03305 & 0.13023 & 0.23518 & 0.33406 & 0.42459\\
$S_2-S_{2,0}$ & 0.03510 & 0.14850 & 0.27265 & 0.39081 & 0.49986\\\bottomrule
\end{tabular}
\end{table}

For the reversal test, we retain the labels of all 32 histories, undo the reflections in reverse order and integrate backward between successive updates. This recovers the initial geometry and covariance to within $2.13\times10^{-12}$, with a forward constraint residual below $7.4\times10^{-12}$. In the continuous test, we set $\Gamma=1$ and use $B_0=0,\pm0.9$, integrating to $t=3$ in 2400 steps. The gain computed from the endpoint covariances agrees with the integral of the entropy rate to within $2.3\times10^{-11}$, and the maximum constraint residual is below $9\times10^{-13}$.

\section{Counterexamples and a finite-band test}\label{sec:spectrum}

A source with several wavenumbers can hide low-order geometrical differences or imitate dissipation in a single-shell fit. Higher spectral moments already appear in semiclassical cosmology \cite{r42,r47}. We give two classical examples and bound the reversible contribution when the spectral band is known.

\subsection{Resolution of curvature derivatives}

Consider independent massless shells and absorb the shell weights into $A_k,B_k,D_k$. Each reversible mode obeys $\dot p_k=-ak^2q_k$. The total energies and curvature combination are then
\begin{align}
 X&=a^{-6}\sum_k D_k,\qquad Y=a^{-2}\sum_k k^2 A_k,\qquad
 \mathcal J\equiv\frac{a^5 W}{4}=\sum_k k^2 B_k,\\
 \dot{\mathcal J}&=\sum_k\!\left(\frac{k^2 D_k}{a^3}-a k^4 A_k\right).
\end{align}
Take $k=1,2$ and $A_k=D_k=1$. Compare $(B_1,B_2)=(0,0)$ with $(4\epsilon,-\epsilon)$, where $0<|\epsilon|<1/4$. Both covariances are positive definite and have the same initial $(a,H,R,\dot R)$ and $\dot{\mathcal J}$, because the opposite-sign correlations cancel in the $k^2$-weighted instantaneous energy-exchange rate ($1^2\cdot4\epsilon+2^2(-\epsilon)=0$). Since the shorter-wavelength $k=2$ shell oscillates faster than the $k=1$ shell, this cancellation breaks at the next derivative, where $\delta\ddot{\mathcal J}=48\epsilon/a^2$ and $\delta R^{(3)}=192\epsilon/a^7$. Thus curvature derivatives through second order do not distinguish these data.

\subsection{Apparent entropy production in a reversible system}

\begin{figure}[htbp]\centering
\includegraphics[width=.98\linewidth]{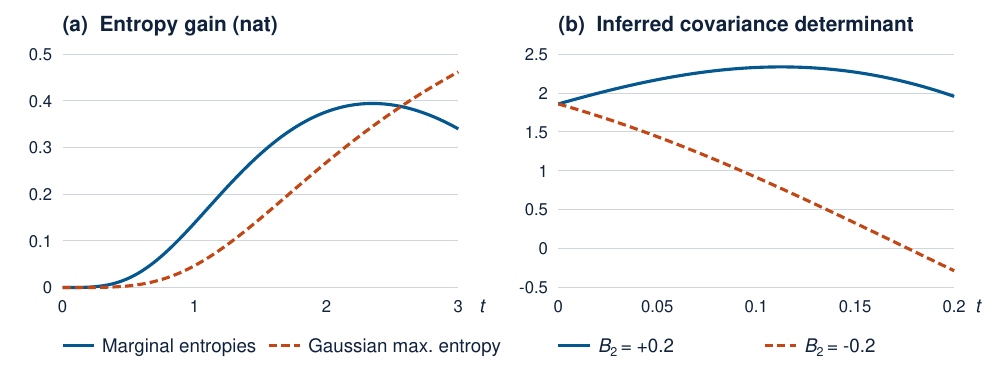}
\caption{(a) Entropy changes for passive marginal readings (blue solid, rising then falling as unobserved correlations return) and continuous independent records with $\Gamma=1$ (orange dashed, increasing monotonically). The latter curve is the gain in the maximum entropy at fixed covariance. (b) Determinants obtained by fitting two reversible two-shell histories to eq.~\eqref{geomd}. The solid and dashed curves have $B_2=+0.2$ and $-0.2$. Both initial determinants are positive yet have opposite initial slopes, illustrating apparent entropy increase or decrease in a strictly reversible system; the dashed branch later leaves the single-shell positivity domain. Time is proper time.}\label{fig:comparison}
\end{figure}

Different spectra can yield the same low-order geometrical data. If such data are fitted with a single shell, the reconstructed determinant may increase even while the actual field evolves reversibly. We call the increase in the inferred Gaussian entropy apparent entropy production. The fit can satisfy the positivity condition in eq.~\eqref{region}, so positive definiteness of the fitted covariance cannot resolve the ambiguity. With $\mathcal U=\sum_k k^2A_k$ and $\mathcal V=\sum_k D_k$, substituting the geometric data into the $k=1$ expression in eq.~\eqref{geomd} gives
\begin{equation}
 \cD_{\mathrm{fit}}=\mathcal U\mathcal V-\mathcal J^2,\qquad
 \dot{\cD}_{\mathrm{fit}}=2\mathcal J\!\left(\frac{\mathcal V}{a^3}-a\mathcal U-\dot{\mathcal J}\right).
\end{equation}
Each shell determinant is conserved, but the fitted rate can have either sign. Set $a_0=1$, $A_1=A_2=D_1=D_2=1/2$, $B_1=0$ and $B_2=b=\pm0.2$. The constraint gives $H_0=\sqrt{3.5/6}$. Thus
\begin{equation}
 \cD_{\mathrm{fit}}(0)=1.86>0,\qquad
 \dot{\cD}_{\mathrm{fit}}(0)=36b=\pm7.2 .
\end{equation}
The positive-slope branch gives the apparent rate $\dot{\cD}_{\mathrm{fit}}/(2\mathcal J^2)=5.625$ without any coupling to records. With fourth-order integration and a forward difference at step size $1/4000$, the slope error is below $4\times10^{-11}$. The product of the true shell determinants drifts by less than $1.4\times10^{-15}$ on $[0,1]$. Figure~\ref{fig:comparison} shows the effect.

Both inferred determinants are initially positive, yet their slopes have opposite signs. This example makes positivity a useful check on the fit but an insufficient test of its dynamical interpretation. An independent constraint on the occupied spectral band can provide a stronger test.

\subsection{A reversible bound for finite spectral bands}\label{sec:spectral-bound}

Suppose an independent measurement places all occupied comoving wavenumbers in $k^2\in[\ell,u]$. The relative shell weights remain unknown. We use a positive spectral measure $\dd\nu(k)$ to describe either discrete shells or a continuous band, and assume that the moments entering the stress and its derivatives exist. Using the same comoving convention for $k$ and $a$, the Friedmann and moment equations give
\begin{equation}
 \mathcal U=a^2(3H^2+R/2),\quad
 \mathcal V=a^6(3H^2-R/2),\quad
 \mathcal J=a^5W/4 .
\end{equation}
Here $\mathcal U=\int k^2A_k\,\dd\nu(k)$ and $\mathcal V=\int D_k\,\dd\nu(k)$. Free reversible evolution gives
\begin{equation}
 \dot{\mathcal J}=\frac{1}{a^3}\int k^2D_k\,\dd\nu(k)
 -a\int k^4 A_k\,\dd\nu(k).
\end{equation}
Since $A_k,D_k\ge0$, the two integrals lie in $[\ell\mathcal V,u\mathcal V]$ and $[\ell\mathcal U,u\mathcal U]$, respectively (tighter bounds incorporating covariance positivity fit within bounded-support moment optimisation \cite{bp}). A necessary condition for reversible free evolution is
\begin{equation}\label{eq:spectral-band}
 \frac{\ell \mathcal V}{a^3}-au\mathcal U\ \leq\ \dot{\mathcal J}\
 \leq\ \frac{u\mathcal V}{a^3}-a\ell \mathcal U .
\end{equation}
As the band shrinks to one wavenumber, the upper and lower bounds coincide with the corresponding single-shell evolution law. For a band of nonzero width, this is a necessary test of reversibility within the free-field model. An observation outside the interval excludes reversible free evolution in that band. An observation inside the interval can still be compatible with other dynamics.

For the two-shell example, $a=1$, $\mathcal U=5/2$, $\mathcal V=1$, and both branches have $\dot{\mathcal J}=-6$. The allowed interval at $k^2\in[1,4]$ is $[-9,3/2]$. Thus both histories pass the reversible test, even though one gives an apparent damping rate of 5.625 when fitted at $k=1$.

If all modes obey the update of section~\ref{sec:records} with the same $\Gamma$, the expression for $\dot{\mathcal J}$ has the additional term $-\Gamma\mathcal J$. Let $k_0^2=(\ell+u)/2$ and $\delta_k=(u-\ell)/2$. Define
\begin{equation}
 r_{\mathcal J}=\dot{\mathcal J}-k_0^2(\mathcal V/a^3-a\mathcal U),\qquad
 M=\delta_k(\mathcal V/a^3+a\mathcal U).
\end{equation}
Equation~\eqref{eq:spectral-band} implies
\begin{equation}\label{eq:gamma-band}
 \left|\Gamma+\frac{r_{\mathcal J}}{\mathcal J}\right|
 \leq \frac{M}{|\mathcal J|},\qquad \mathcal J\ne0 .
\end{equation}
If every rate in the allowed interval is positive, a common positive damping rate is required within this record model. For the two-shell initial data, the interval centres are $\pm2.8125$ and the half-width is $6.5625$, so both contain $\Gamma=0$. If the rates vary between shells, the geometry constrains the weighted combination $\int k^2\Gamma_kB_k\,\dd\nu(k)$. Contributions of opposite sign may then cancel even when individual rates are positive. Applying the test to measured data also requires propagating the uncertainty in $\dot{\mathcal J}$, which contains the second proper-time derivative of scalar curvature.

\section{Discussion and conclusions}\label{sec:discussion}

The two inverse problems use different kinds of data. Local equal-time correlations determine the spatial metric under the regularity assumptions of the embedding. Correlations between events constrain a propagation equation, and two calibrated probe masses then fix the scale needed to turn its cone into a spacetime metric. In the reverse direction, curvature can be used to infer matter statistics once the gravitational equations and source spectrum are specified.

In the spatial reconstruction, the information deficit under a fixed-strength noisy readout determines the leading quadratic form. The leading quartic bias cancels in the curvature estimate, but finite-sample normalisation still affects the inferred curvature. Equal-time tensor spectra also leave the frequency dependence undetermined. These limitations explain why the propagation reconstruction requires cross-event data and an independent test that a common differential relation holds.

The hypersurface-deformation calculation supplies the metric dynamics for the restricted canonical model. It lets us study test probes and a gravitating source on the same evolving geometry. This paired calculation shows that small metric errors may still produce appreciable errors in curvature derivatives. The test uses external cross-window alignment, and obtaining that alignment from the event correlations themselves remains an independent inverse problem.

For a source with one known wavenumber, curvature separates kinetic and gradient energy, and the curvature derivative determines the cross-covariance. Two states can therefore have the same initial stress and entropy and still give different expansion histories. Independent records make the determinant a geometric monotone because the interactions change the covariance while preserving the instantaneous stress. A local symplectic coupling that exchanges energy with an environment would change the stress entering the field equations and would require a new entropy balance \cite{r30,r48}.

The reversible two-shell counterexample shows that a fitted geometric monotone can be sensitive to unresolved spectral structure. With independent information about the band, eq.~\eqref{eq:spectral-band} makes it possible to bound this reversible contribution. A model with a common record-induced rate then gives the compatible interval in eq.~\eqref{eq:gamma-band}. The bounds apply to classical fields on a shared homogeneous metric. Extending the result to quantum environments or local covariant interactions would require controlling the contribution of the environment to both the stress and the observable correlations.

\appendix
\section{Pointwise curvature bias at finite sample size}\label{app:sample}

Let a smooth real Gaussian field on an $n$-manifold have mean zero and unit variance. Gather $m$ independent realisations into $Y(x)$ and normalise to $Y/\|Y\|$. In population normal coordinates, the second derivatives of the population embedding $f$ split as $f_{ij}=-\delta_{ij}f+\mathcal B_{ij}$. The spherical second fundamental form $\mathcal B_{ij}$ is perpendicular to the field and its first derivatives.

After removal of the radial component, the derivative Gram matrix is a sum of independent Gaussian outer products. Gaussian orthogonality gives independent variables $s=\|Y\|^2$ and $L_{\mathrm W}$ with
\begin{equation}
 s\sim\chi_m^2,\qquad L_{\mathrm W}\sim{\mathrm{Wishart}}_n(1_n,m-1),\qquad
 \widehat G=\frac{L_{\mathrm W}}{s}.
\end{equation}
Conditional on $Y,\partial Y$, the remaining normal space has dimension $m-n-1$. Let $\mathcal R$ be the population scalar curvature, with sphere contribution $n(n-1)$. Conditional Gaussian averaging in the Gauss equation gives
\begin{align}
 \E\big[\widehat{\mathcal R}-n(n-1)\,\big|\,Y,\partial Y\big]
 &=s(m-n-1)\sum_{i,j,k,l}(L_{\mathrm W}^{-1})_{ij}(L_{\mathrm W}^{-1})_{kl}T_{ijkl},\\
 T_{ijkl}&=\langle \mathcal B_{ij},\mathcal B_{kl}\rangle-\langle \mathcal B_{il},\mathcal B_{kj}\rangle .
\end{align}
The antisymmetric contraction can be written in terms of second minors of $L_{\mathrm W}^{-1}$. Orthogonal invariance makes the expectations of the nonprincipal minors vanish. Each principal second minor equals the reciprocal determinant of the matching two-dimensional Schur complement, which is the effective block left after eliminating the remaining directions. Its Wishart degrees of freedom are $m-n+1$, so its determinant factorises into independent chi-squared variables with $m-n+1$ and $m-n$ degrees of freedom. For $m>n+2$ the inverse determinant has finite expectation $[(m-n-1)(m-n-2)]^{-1}$. Substitution into the conditional curvature formula yields
\begin{equation}
 \E\widehat{\mathcal R}=n(n-1)+\frac{m}{m-n-2}\big[\mathcal R-n(n-1)\big].
\end{equation}
The factor $m/(m-n-2)>1$ systematically amplifies the deviation from the unit-sphere curvature $n(n-1)$ and diverges as $m\to n+2$ owing to heavy-tailed inverse-Wishart fluctuations of the sample metric. For a flat plane with $m=16$, the expected estimated sectional curvature is $-1/3$. The mean over 30,000 simulations is $-0.32677$ with standard error 0.00864, showing that pointwise finite-sample normalisation does not merely add random noise but systematically induces spurious nonzero curvature even on an intrinsically flat space. A fixed mean does not control variance. Consider a flat torus embedded in a sphere with extrinsic radius $r$ by
\[
 f=(r\cos(x/r),r\sin(x/r),r\cos(y/r),r\sin(y/r),\sqrt{1-2r^2}),
 \quad 0<r\le1/\sqrt2 .
\]
The induced metric is Euclidean, while shrinking $r$ coils the flat surface more tightly and increases its extrinsic curvature $\|\mathcal B_{11}\|^2=\|\mathcal B_{22}\|^2=r^{-2}-1$, with $\mathcal B_{12}=0$ and $\langle\mathcal B_{11},\mathcal B_{22}\rangle=-1$. Gaussian pairing gives the conditional product variance $(r^{-2}-1)^2+1$ for each independent normal component. The Gauss equation sums these products with positive factor $s/\det L_{\mathrm W}$ independent of $r$. The curvature variance therefore grows without bound as $r\to0$ at $m=16$, showing that finite-sample curvature variance is governed by extrinsic embedding curvature rather than intrinsic geometry alone. This result concerns pointwise geometry before neighbourhood estimation.

\section{Equal-time tensor spectrum and propagation}\label{app:tensor}

Flow-induced geometry, composite gravitons and scalar-induced gravitational waves employ different dynamical inputs \cite{r26,r27,r28}. Here we compute the equal-time tensor spectrum of a sample metric from three-dimensional stationary isotropic Gaussian fields.

Normalise the population variance to one and let $\nu$ be the radial probability measure. With $\gamma_0=\tfrac13\int s^2\nu(\dd s)$, the leading fluctuation is
\begin{equation}
 \sqrt m\big(\widehat G_{ij}-\gamma_0\delta_{ij}\big)
 =\frac1{\sqrt m}\sum_{\alpha=1}^m
 \big(\partial_i X_\alpha\partial_j X_\alpha-\gamma_0\delta_{ij}X_\alpha^2\big)+o_P(1).
\end{equation}
A unit TT polarisation projects onto tensor components transverse to the wavevector with zero trace. The term proportional to $\delta_{ij}$ drops out. In the convention $C(x)=\int e^{ip\cdot x}\mu(\dd p)$, the magnitude $k$ of the sum of two independent isotropic wavevectors of lengths $s,t$ has density $k/(2st)$ on $|s-t|<k<s+t$. Dividing by the sphere area and performing Gaussian contractions and the azimuthal average gives
\begin{align}
 16\pi k P_{\TT}(k)&=\iint_{|s-t|<k<s+t}\frac{\ell^4}{st}\,\nu(\dd s)\nu(\dd t),\\
 \ell^2&=\frac{[(s+t)^2-k^2][k^2-(s-t)^2]}{4k^2}.
\end{align}
The kernel is bounded by $\ell^4/(st)\le st$, so a finite second moment suffices for dominated convergence. The support condition shrinks to equal radii as $k\to0$. Consequently, only equal, nonzero radii with positive point mass can contribute to the limit. Each such point mass corresponds to a shell of exactly defined radius, and the limit is
\begin{equation}
 \lim_{k\to0}16\pi k P_{\TT}(k)=\sum_j w_j^2 s_j^2 .
\end{equation}
Here $w_j$ is the probability at radius $s_j>0$. At $k=0.002$ the normalised spectrum is 0.999998 for a unit shell and 0.010669 for a uniform radial band $[0.9,1.1]$, confirming that the $1/k$ infrared tensor scaling is sustained only by discrete spectral shells and vanishes rapidly once the microscopic spectrum is broadened into a continuous band. Even a $1/k$ equal-time spectrum is compatible with imposing a frequency independent of $k$ while keeping the equal-time covariance fixed. The dispersion relation requires multitime data.

\section{Closure in the restricted generator class}\label{app:closure}

We consider the restricted version of the canonical closure problem of refs.~\cite{hkt,r11}.

Let the spatial dimension be $n>1$ and the pure geometry density be $\sqrt\gamma F(\mathcal R,P^{ij};\gamma_{ij})$, where $\mathcal R$ is spatial scalar curvature. Assume smooth $F$, even in the momenta, with no momentum derivatives or fixed background tensors. On a connected branch take $U=\partial_{\mathcal R}F\ne0$.

Raise both indices of the momentum derivative to obtain $F_P^{ij}$ and set $Q^{ij}=F_P^{ij}-\gamma^{ij}\tr F_P$. In the antisymmetric bracket, only the curvature variation gives derivatives of the lapses. Integrating by parts gives the off-shell condition
\begin{equation}
 U\nabla_i Q^{ij}-Q^{ij}\nabla_i U
 =U^2\nabla_i\!\left(\frac{Q^{ij}}{U}\right)=-2\nabla_i P^{ij}.
\end{equation}
At a normal-coordinate origin, vary $\partial_i\mathcal R$ and $\partial_iP^{kl}$ independently. With $Y^{ij}=Q^{ij}/U$, comparison of coefficients gives
\begin{equation}
 \partial_{\mathcal R}Y^{ij}=0,\qquad \dd_P Y^{ij}=-2U^{-2}\dd_P P^{ij}.
\end{equation}
The momentum derivative condition says that each independent component of $Y^{ij}$ depends only on the matching component of $P^{ij}$. All those component functions have the same derivative $-2U^{-2}$. Since there are at least two independent components, the equality of their derivatives at arbitrary momenta makes this common slope independent of the momenta. Independence from $\mathcal R$ and spatial covariance then fix $U$ to a constant on the chosen branch. Integrating in the momenta and removing the linear term by evenness gives the trace-free positive branch $U=-1/\kappa$ and
\begin{equation}
 F=\kappa\!\left(P^{ij}P_{ij}-\frac{P^2}{n-1}\right)
 -\frac{\mathcal R-2\Lambda}{\kappa}.
\end{equation}
This result uses the undeformed algebra and the stated dependence on the spatial curvature. Different algebras or additional fields require another closure analysis \cite{r12}.

\section{An independent inhomogeneous test on a torus}\label{app:gowdy}

To test the separation of equal-entropy initial data beyond FLRW, take an inhomogeneous Gowdy spacetime on a three-torus with zero polarisation variable \cite{gow,gow2,r25}. Two spatial symmetries reduce the dynamics to time and one spatial coordinate. We compare the histories on slices of the same area of the symmetry orbits, denoting that area coordinate by $t$. The metric and massless field are
\begin{equation}
 \dd s^2=e^{\lambda/2}t^{-1/2}(-\dd t^2+\dd z^2)+t(\dd x^2+\dd y^2),\qquad
 \phi=q_c\cos z+q_s\sin z+Q\cos 2z .
\end{equation}
The three modes are independent, with equal covariances for $q_c,q_s$. The field obeys $\phi_{tt}+t^{-1}\phi_t-\phi_{zz}=0$. With $p_k=tq_k'$, the modes have $A'_k=2B_k/t$, $B'_k=D_k/t-tk^2A_k$ and $D'_k=-2tk^2B_k$. The Einstein equations for the conformal factor give
\begin{equation}
 \lambda_t=2t\,\E(\phi_t^2+\phi_z^2),\qquad
 \lambda_z=4t\,\E(\phi_t\phi_z).
\end{equation}

Set $\lambda=0$ at $t=1$. Both first-shell modes have initial covariances $(A_1,B_1,D_1)=(1,\pm r,1)$ and the second shell has $(A_2,B_2,D_2)=(0.36,0,0.16)$. Substituting $\lambda(t,z)=\lambda_0(t)+\lambda_4(t)\cos4z$ gives
\begin{equation}
 \lambda'_0=2\!\left(\frac{D_1}{t}+tA_1\right)+\frac{D_2}{t}+4tA_2,\qquad
 \lambda_4=B_2 .
\end{equation}
The two initial stresses agree pointwise, but their subsequent changes differ. Differentiating $(D_1/t+tA_1)'=A_1-D_1/t^2$ gives $\delta\lambda_0=8r(t-1)^3/3+O((t-1)^4)$. The inhomogeneous component $\lambda_4$ is common to the two histories. At the same orbit area, the ratio of proper longitudinal circumferences is therefore $\exp(\delta\lambda_0/4)$, reaching $1.339676$ at $t=2$ for $r=0.75$---a macroscopic difference of about $34\%$ driven solely by reversing the first-shell cross-correlation sign despite identical initial pointwise stress and spatial inhomogeneity $\lambda_4$. With 960 steps on $[1,4]$, fourth-order differencing gives an interior residual below $1.34\times10^{-9}$ for the $tt,zz,tz$ components of $R_{\mu\nu}=\E(\partial_\mu\phi\partial_\nu\phi)$. The conformal factor cancels from the matter equation in this reduction, while section~\ref{sec:inverse} tests the full feedback in the FLRW case.

\acknowledgments

During the preparation of this work the authors used ChatGPT and Gemini to assist in writing derivation code and in language editing. All derivations, conclusions and figures were verified or produced by local code. The authors take full responsibility for the content of the publication.

\end{document}